\documentclass[12pt,a4paper]{article}
\usepackage{amsfonts,latexsym}
\usepackage{graphicx,color}
\usepackage{dcolumn}
\usepackage{graphicx}
\usepackage{amsmath}
\usepackage{amsfonts}
\usepackage{amssymb}

\renewcommand{\thefootnote}{\fnsymbol{footnote}}

\begin{document}

\vspace{12mm}

\begin{center}
{{{\Large {\bf Scalarized black holes with an inverted Higgs potential: the approach to zero-temperature}}}}\\[10mm]
{Hong Guo$^1$\footnote{e-mail address: hong\_guo@pku.edu.cn} and Yun Soo Myung$^{3}$\footnote{e-mail address: ysmyung@inje.ac.kr}}\\[8mm]
{${}^1$Kavli Institute for Astronomy and Astrophysics, Peking University, Beijing 100871, China\\[0pt]}
{${}^2${Center for Quantum Spacetime, Sogang University, Seoul 04107, Republic of  Korea\\[0pt] }}
\end{center}

\vspace{1mm}

\begin{abstract}
We study the scalarization and the zero-temperature limit of magnetically charged black holes in Einstein-Euler-Heisenberg-scalar  theory with an inverted Higgs potential $V(\phi)=4(\alpha\phi^2-\beta\phi^4)$,  showing  a violation of the weak energy condition.
We construct fully backreacted scalarized black holes with nondegenerate horizons.  It is shown that their temperature approaches zero through a divergent gravitational redshift rather than the formation of a degenerate horizon.
The resulting nonuniform geometry consists of a hairy inner region and a bald extremal exterior separated by an infinitely long throat.
The low-temperature behavior follows power laws governed by the AdS$_2$ scaling dimension of the bald extremal background.
Using the near-horizon expansion and entropy function formalism, we show that the extremal black hole with  constant scalar hair has de Sitter asymptotics, while a global weighted-pressure identity excludes asymptotically flat extremal black holes with nonconstant scalar hair under the stated horizon conditions.
These results establish a distinction between the zero-temperature limit of nondegenerate scalarized black holes and extremal black holes with degenerate horizon.
\end{abstract}
\vspace{4mm}

\hspace{11.5cm}
\newpage
\renewcommand{\thefootnote}{\arabic{footnote}}
\setcounter{footnote}{0}


\section{Introduction}
Scalarization provides a dynamical mechanism for the formation of hairy black holes and it plays a key to understand the interaction between gravity and matter beyond the mere existence of numerical black hole solutions.
A nonminimal scalar coupling to the Gauss-Bonnet (GB) term  can give rise to spontaneous scalarization of Schwarzschild black hole triggered by tachyonic scalar~\cite{Doneva:2017bvd,Silva:2017uqg,Antoniou:2017acq}.
Similarly, a nonminimal coupling to the Maxwell term leads to spontaneous scalarization of Reissner-Nordstr\"{o}m (RN) black hole in the Einstein-Maxwell-Scalar (EMS) theory~\cite{Herdeiro:2018wub}.
While the construction of extremal scalarized solutions in the former theory remains challenging, the latter admits extremal black holes with scalar hair when both electric and magnetic charges are present~\cite{Astefanesei:2019pfq}. 
Recently, two extremal black hole solutions with constant scalar hair were obtained in an extended EMS theory involving two distinct scalar couplings to two $U(1)$ gauge fields~\cite{Chew:2026clh}.

Asymptotically flat black holes with scalar hair can also exist when the assumptions underlying the scalar no-hair theorems are violated, for instance, when the scalar potential contains a negative region or the scalar energy density violates the weak energy condition (WEC)~\cite{Bekenstein:1995un,Herdeiro:2015waa}.
Such hairy black holes can be constructed in Einstein gravity minimally coupled to a scalar field, also known as Einstein-Klein-Gordon (EKG) theory, with a scalar potential $V(\phi)$ that admits negative values. 
In this case, although the bald background is stable against linear scalar perturbations, the field equations admit a single branch of hairy black hole solutions associated with the violation of the WEC.
Single branches of hairy black holes have been obtained in EKG theory with asymmetric scalar potentials containing a negative region~\cite{Corichi:2005pa,Gubser:2005ih,Chew:2022enh,Chew:2024rin}.  
Similar solutions have been constructed using an inverted Higgs potential of the form $V(\phi)=\mu^2\phi^2-\Lambda\phi^4$~\cite{Chew:2023olq}, as well as a nonpositive scalar potential $V(\phi)=-\alpha^2\phi^6$~\cite{Chew:2024evh,Guo:2025ksj}.
These studies suggest a close connection between the violation of the WEC and the existence of a single branch of hairy black holes.  
 
Despite the progress in constructing hairy black hole solutions, establishing the existence of their extremal counterparts remains a challenging problem, both analytically and numerically. 
A well-known example is the Bocharova-Bronnikov-Melnikov-Bekenstein (BBMB) black hole, which arises in Einstein gravity conformally coupled to a scalar field~\cite{Bocharova:1970skc,Bekenstein:1974sf}.
The scalarization of RN black holes near extremality has also been investigated in Einstein-Maxwell-Gauss-Bonnet-scalar theory with a quadratic scalar coupling to the GB term~\cite{Brihaye:2019kvj}, where an analysis of the extremal near-horizon geometry suggested the emergence of two branches of scalarized black holes.
More recently, we investigated extremal black holes with scalar hair in Einstein--Euler--Heisenberg (EEH) gravity extended by two nonminimal scalar couplings to the Maxwell term~\cite{Guo:2026wia}.
The entropy-function formalism~\cite{Sen:2005wa} has also been employed in the construction and analysis of extremal black holes with scalar hair~\cite{Marrani:2017uli,Marrani:2022hva,Myung:2026ook}.

In this work, we investigate the scalarization of EEH black holes in Einstein-Euler-Heisenberg-scalar (EEHS) theory with a minimally coupled scalar field governed by the inverted Higgs potential $V(\phi)=4(\alpha\phi^2-\beta\phi^4)$, focusing on the approach to zero temperature and the existence of extremal black holes with scalar hair.
This potential is of particular interest because its negative region allows for a violation of the WEC, providing a mechanism for supporting scalar hair in the absence of a tachyonic instability.
We construct a single branch of nondegenerate scalarized black holes associated with the C-horizon and investigate its behavior in the low-temperature regime.
The zero-temperature limit can, in principle, be approached in two distinct ways, either through the formation of a degenerate horizon or through a divergent gravitational redshift while the hairy horizon retains a simple zero of the metric function.
We show that the solutions considered here follow the latter route, approaching a nonuniform limiting geometry in which an infinitely long throat separates an inner region ($r<r_e$) containing scalar hair and a nondegenerate horizon from a bald extremal exterior ($r>r_e$).

To determine whether extremal black holes with a degenerate horizon can support scalar hair in the same theory, we further examine the conditions imposed by a degenerate horizon.
Using both a direct near-horizon expansion and the entropy-function formalism applied to the Bertotti-Robinson geometry (AdS$_2\times S^2$), we show that the horizon value of the scalar field must lie at a stationary point of the potential, satisfying $V'(\phi_h)=0$.
Solutions with nonzero constant scalar hair correspond to EEH-de Sitter black holes rather than asymptotically flat extremal black holes.
We also investigate the existence of extremal solutions with nonconstant scalar hair subject to the asymptotic boundary condition $\phi_\infty=0$ and show that such solutions are excluded under the assumed horizon conditions.
These results establish the distinction between the zero-temperature limit of nondegenerate scalarized black holes and extremal black holes with degenerate horizons, clarifying the relationship between nondegenerate hairy solutions and extremal configurations with constant or nonconstant scalar fields.

\section{Generic EEHS theory with scalar potential } \label{sec:theory}

We begin with the generic Einstein-Euler-Heisenberg-scalar theory with potential~\cite{Bakopoulos:2024hah}
\begin{eqnarray}
S=\frac{1}{16\pi}\int  d^4x\sqrt{-g}\Big[R-2\nabla^\mu\phi\nabla_\mu\phi-V(\phi)-F^2-\left(2\gamma F^\mu_{~\nu} F^\nu_{~\rho} F^\rho_{~\delta} F^\delta_{~\mu}-\eta F^4\right)\Big],\label{action}
\end{eqnarray}
where $R$ denotes the scalar curvature, $V(\phi)$ is a scalar potential,   $F^2=F_{\mu\nu}F^{\mu\nu}$ represents Maxwell term,  and $F^4=(F^2)^2$ denotes a nonlinear electrodynamics (NED) term.
Here,  $\gamma$ and $\eta$ represent two  coupling constants for two NED terms.
To obtain EEH black holes with scalar hair, we introduce the inverted Higgs potential as 
\begin{eqnarray}
V(\phi)=4(\alpha\phi^2-\beta\phi^4) \label{scalar-p}
\end{eqnarray}
with two potential parameters $\alpha$ and $\beta$.
Variation of the action \eqref{action} with respect to $g_{\mu\nu}$, $\phi$, and $A_\mu$ leads to   three equations of motion 
\begin{eqnarray}
&&R_{\mu\nu}-\frac{1}{2}R g_{\mu\nu}=2{\partial _\mu}\phi{\partial_ \nu}\phi-g_{\mu\nu}\Big({\partial }^\mu\phi {\partial }_\mu \phi+\frac{V(\phi)}{2}\Big)+2T_{\mu\nu},\label{eqG}\\
&&\Box  \phi -\frac{1}{4}\frac{dV(\phi)}{d\phi}=0,\label{eqKG}\\
&&{\partial_ \mu}\Big[\sqrt{-g}F^{\mu\nu}+(4\gamma F^\mu_{~\kappa} F^\kappa_{~\lambda} F^{\nu\lambda}-2\eta F^2 F^{\mu\nu})\Big]=0,\label{eqMaxwell}
\end{eqnarray}
where $T_{\mu\nu}$ is the energy-momentum tensor  defined by
\begin{eqnarray}
T_{\mu\nu}&=&F^{\alpha}_\mu F_{\nu \alpha}-\frac{1}{4}g_{\mu\nu }F^2\nonumber\\
&&+ 4\gamma F^\alpha _\mu F^\beta_\nu F^\eta_\alpha F_{\beta\eta} -\frac{\gamma}{2} g_{\mu\nu} F^\alpha_\beta F^\beta _\zeta F^\zeta _\delta F^\delta_\alpha -2\eta F^\xi_\mu F_{\nu\xi}F^2+\frac{\eta}{4}g_{\mu\nu} F^4.\nonumber
\end{eqnarray}
For a magnetically charged configuration with $\bar{A}=P\cos\theta d\varphi$
\begin{equation}
\bar{F}^2=\frac{2P^2}{r^4},\qquad \bar{F}^\mu_{~\nu} \bar{F}^\nu_{~\rho} \tilde{F}^\rho_{~\delta} \bar{F}^\delta_{~\mu}=\frac{2P^4}{r^8},\qquad \bar{F}^4=\frac{4P^4}{r^8}, \label{invariants}
\end{equation}
 we obtain  the magnetic EEH black hole~\cite{Yajima:2000kw} 
\begin{eqnarray}
&&ds^2_{\rm EEH}=\bar{g}_{\mu\nu}dx^\mu dx^\nu=-B(r) dt^2+\frac{dr^2}{B(r)} +r^2d\Omega^2_2,  \nonumber \\
&& B(r)=1-\frac{2M}{r}+\frac{P^2}{r^2}-\frac{2\epsilon P^4}{5r^6} \label{dRN-bh}
\end{eqnarray}
 with $\epsilon=\eta-\gamma$.

\begin{figure*}[t!]
   \centering
    \includegraphics[width=0.47\textwidth]{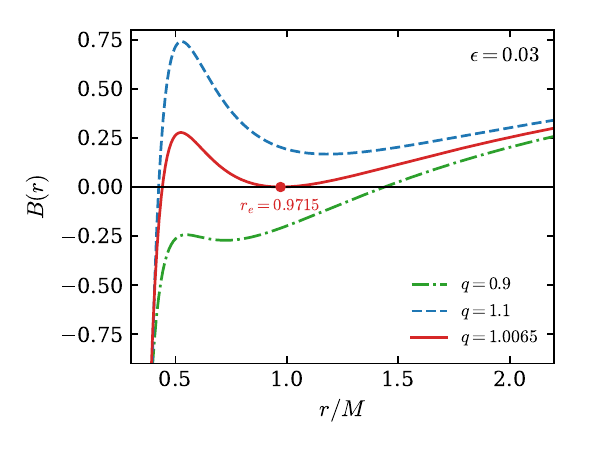}
   \includegraphics[width=0.47\textwidth]{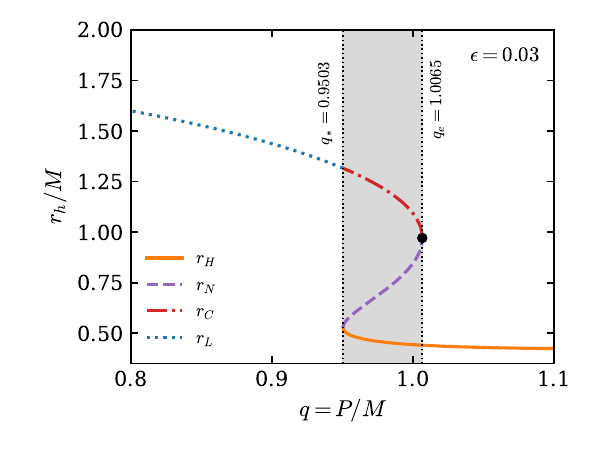}
\caption{(left) Metric function $B(r,M=1,q,\epsilon=0.03)$ at $q=0.9,\,1.0065,\,1.1$.
At $q_e=1.0065$, one real root and one double root imply  a degenerate horizon.
(right) Four horizon branches (low $r_{L}$, cold $r_{C}$, negative $r_{N}$, hot $r_{H}$) as functions of $q$ at $\epsilon=0.03$.
The shaded region represents  the narrow window $q\in[q_*=0.95,q_e]$ in which three horizons coexist and  its upper bound denotes  the extremal point.}
\label{fig:background}
\end{figure*}
In the present work, we  consider the regime $\epsilon\le0.08$, where Eq.~\eqref{dRN-bh} is allowed to possess multiple horizons. This choice is a necessary step to obtain a degenerate horizon.  We fix $\epsilon=0.03$ and $M=1$, and write $q=P/M$ throughout the paper.
The left panel of Fig.~\ref{fig:background} indicates  how a degenerate horizon appears  as $q$ grows. 
For $\epsilon<0.08$ case, the horizon equation $B(r)=0$ determines at most three positive roots, whose number can be  controlled by  two turning points of the horizon curve, $q_*=0.9503\simeq 0.95$ at $r_s\simeq0.529M$ and $q_e=1.00648\simeq 1.0065$ at $r_e\simeq0.9715M$. 
For $q<q_*$, there is a single horizon and  this  represents  the Schwarzschild radius $r=2M$ at $q=0$. 
At $q=q_*$, the inner pair of $r_N$ and  $r_H$ is born at a saddle node with double root $r\simeq0.529M$. 
For $q_*<q<q_e$, three horizons coexist like as  $r_H<r_N<r_C$. 
At $q=q_e$, the branches $r_N$ and $r_C$ merge into the degenerate horizon $r_e$, the bald extremal point, because $r_N$  may play the role of the inner horizon of $r_C$. 
For $q>q_e$,  $r_H$ remains only. 
Following the thermodynamic interpretation of Ref.~\cite{Myung:2025zxu}, the branches are labeled $r_L$ (low temperature), $r_C$ (cold), $r_N$ (negative) and $r_H$ (hot). 
In this notation, $r_L$ and $r_C$ are not two independent horizons but two segments of the same outer horizon, split at the turning point $q_*$, with their charge ranges $q_L\in[0,q_*]$ and $q_C\in[q_*,q_e]$. 
The ranges of the inner pair are represented as $q_N\in[q_*,q_e]$ and $q_H\in[q_*,\infty)$. 
We note that $r_L$ and $r_H$ are connected to each other for $\epsilon>0.08$, making the single horizon,  but they are disconnected for $\epsilon<0.08$. In this work, we prefer  the latter. 

At this stage, we explore the degenerate horizon for bald EEH black hole. 
Imposing $B=B'=0$ and eliminating $M$ leads to 
\begin{equation}
r_e^2=P^2-\frac{2\epsilon P^4}{r_e^4},\qquad
N_2\equiv\frac{1}{2}B''(r_e)=\frac{1}{r_e^2}\Big[1-\frac{4\epsilon P^4}{r_e^6}\Big], \label{loweq-3}
\end{equation}
so that one has the extremal metric function  $B_e(r)\simeq N_2 (r-r_e)^2$. 
For $\epsilon=0.03$ and $M=1$, this gives $q_e=1.00648$, $r_e=0.9715$ and $N_2=0.9043$.

\section{Scalarized C-horizon black hole}\label{sec:cold}

It would be better to construct scalarized nondegenerate black holes on the C horizon over the narrow window $q\in[q_*,q_e]$. Here,  we choose C-horizon only because  it contains an extremal black hole at $q=q_e$ which  all scalarized branches accumulate.
For this purpose, we need to consider the metric and fields as~\cite{Herdeiro:2018wub}
\begin{eqnarray}\label{nansatz}
&&ds^2_{\rm SBH}=-N(r)e^{-2\delta(r)}dt^2+\frac{dr^2}{N(r)}+r^2(d\theta^2+\sin^2\theta d\varphi^2), \nonumber \\
&&N(r)=1-\frac{2m(r)}{r},\quad \phi=\phi(r),\quad A=P\cos\theta d\varphi.
\end{eqnarray} 
Substituting  Eq.~\eqref{nansatz} into Eqs.~\eqref{eqG} and \eqref{eqKG}, we have three equations
\begin{eqnarray}
&&r^2[N(r)+rN'(r)-1]+P^2-\frac{2\epsilon P^4}{r^4}
+r^4[N(r)\phi'^2(r)+\frac{V(\phi)}{2}]=0, \label{neom1}\\
&&\delta'(r)=-r\phi'^2(r), \label{neom2}\\
&&[e^{-\delta(r)} r^2 N(r)\phi'(r)]'
-\frac{r^2e^{-\delta(r)}}{4}V'(\phi)=0. \label{neom3}
\end{eqnarray}
Using Eq.~\eqref{neom2} to eliminate $\delta'(r)$, the scalar equation reduces to
\begin{equation}
\Big[r^2N(r)\phi'(r)\Big]'+r^3N(r)\phi'^3(r)-\frac{r^2V'(\phi)}{4}=0. \label{neom3p}
\end{equation}
Hence, we note that Eqs.~\eqref{neom1} and \eqref{neom3p} form a closed system for determining $\{N,\phi\}$.  On the other hand,  $\delta(r)$ will be determined by direct integration of Eq.~\eqref{neom2} with the boundary condition $\delta(\infty)=0$ at infinity.

\subsection {No tachyonic instability in the linearized theory}\label{sec:linear}

\begin{figure*}[t!]
   \centering
   \includegraphics[width=0.45\textwidth]{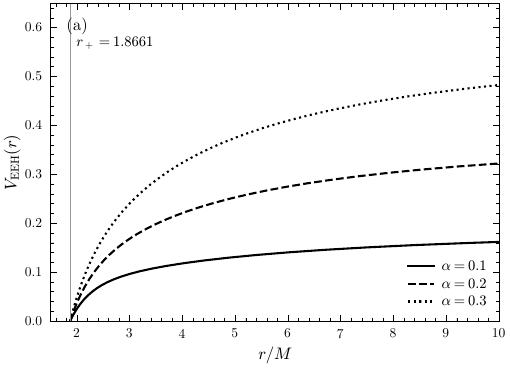}
   \includegraphics[width=0.45\textwidth]{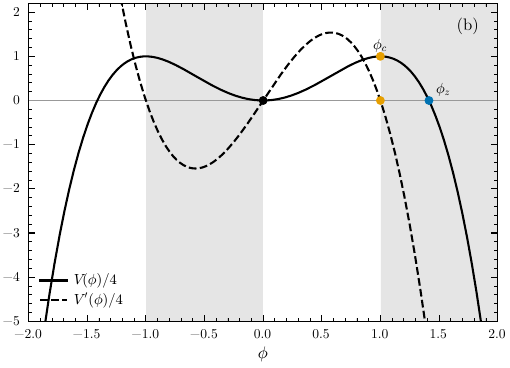}
\caption{(left) Linearized scalar potential $V_{\rm EEH}(r)$ of Eq.(\ref{pot})  for $M=1$, $\epsilon=0.03$, and $q=0.5$ with $\alpha=0.1,0.2,0.3$. These all are positive outside the horizon $r=r_+=1.8664$. (right)  Inverted Higgs potential and its derivative  $V(\phi)/4$ and $V'(\phi)/4$ with $\alpha=2$ and $\beta=1$. The shaded region denotes $V'(\phi)<0$. A black point at $\phi=0$ is also a solution to $V'(\phi)=0$ .  An orange point represents the other root to $V'(\phi)=0$ at $\phi=\phi_c=\sqrt{\alpha/2\beta}=1$, while a blue point denotes the root to $V(\phi)=0$ at $\phi=\phi_z=\sqrt{\alpha/\beta}=1.414$.
}
\label{fig:linear}
\end{figure*}

Linearizing Eq.~\eqref{eqKG} around the background \eqref{dRN-bh} with $\phi=0$ and decomposing in spherical harmonics gives a linearized  scalar equation 
\begin{equation}
\big[r^2B(r)\delta\phi'\big]'+\Big[-2\alpha r^2-\ell(\ell+1)\Big]\delta \phi=0
\label{lin-eq}
\end{equation}
 with $\delta \phi'=d\delta \phi/dr$. 
 Equivalently, introducing  $\delta \phi=\psi/r$ and $dr_*=dr/B$, we can rewrite the linearized scalar equation in terms of  the Schr\"odinger form
\begin{equation}
\frac{d^2\psi}{dr_*^2}=V_{\rm EEH}(r)\psi,\qquad
V_{\rm EEH}(r)=B\Big[\frac{\ell(\ell+1)}{r^2}+\frac{B'}{r}+2\alpha\Big]. \label{pot}
\end{equation}
The linearized scalar potential $V_{\rm EEH}$ is always positive for $\alpha>0$  and it is displayed in the left panel of Fig.~\ref{fig:linear}.
This implies that there is no tachyonic instability and thus, one expects to find   the single branch of scalarized black holes from the nonlinear scalarization.

This conclusion follows more generally from an integral identity. 
Multiplying the radial scalar equation~(\ref{lin-eq}) by $\delta\phi$ and integrating by parts from the horizon to infinity, the boundary term $r^2B\delta\phi\delta\phi'$ vanishes at both endpoints. 
Here we use $B(r_h)=0$, bounded scalar behavior at the horizon, and exponential decay at infinity. 
We obtain
\begin{equation}
\int_{r_h}^\infty dr
\left[
r^2B(\delta\phi')^2+
\left(2\alpha r^2+\ell(\ell+1)\right)(\delta\phi)^2
\right]=0.
\label{eq:positive}
\end{equation}
For $\alpha>0$, $B>0$ outside the horizon and the integrand is nonnegative. 
The only solution is therefore $\delta\phi\equiv0$. 
Thus, for any  $q$ and angular number $\ell$, a bald EEH black hole does not admit any nontrivial  scalar zero modes that are finite at the horizon and decays at infinity.

This distinguishes our model from conventional spontaneous scalarization. 
In nonminimally coupled theories, the curvature or electromagnetic field can make the scalar effective mass squared negative, spoiling the positivity of the integral and allowing static zero modes at suitable parameters. 
Infinite hairy branches may then bifurcate at these critical points. 
Here, the mass squared ($2\alpha$) of a linearized  scalar remains positive, so there is no analogous linear bifurcation.  It is clear that the scalar hair will be found  by solving  the full nonlinear equations.

\subsection{Scalar potential observation }\label{sec:scalarP}

Even though there is no tachyonic instability, scalarzed black holes are found if the scalar potential includes a negative region  through nonlinear scalarization. This is related closely to the violation of the weak energy condition. 
In this case, one may consider the full scalar equation in the EEH black hole background
\begin{equation}\label{non-ls}
\bar{\square} \phi-\frac{V'(\phi)}{4}=0.
\end{equation}
For $\phi=\phi_c>0$ such that
\begin{equation}
V'(\phi)=0 \to \phi_c=\sqrt{\frac{\alpha}{2\beta}},
\end{equation}
one  may find  the EEH Black hole  with  constant scalar $\phi=\phi_c$ as seen from Eq.(\ref{neom3}) ~\cite{Minamitsuji:2018xde}. We note that $\phi=0$ is also the other root to $V'(\phi)=0$. 
We  propose that $\phi_c$ may play a similar role as the critical spin $a_c$ in the spin-induced Kerr black hole scalarization~\cite{Berti:2020kgk,Hod:2020jjy,Lai:2022spn}, but it belongs to a scalar field itself.
Furthermore, it suggests multiple branches of scalarized black holes because  $V(\phi)$ is similar to  a polynomial coupling function for nonlinear scalarization in the Einstein-Gauss-Bonnet-Scalar (EGBS) theory~\cite{Zou:2024wsk}.
This EGBS theory requires the regularity condition on the scalar and its derivative at the horizon, implying $\phi_c=\phi_H$ with  $\phi_H=\phi(r_+)$ the horizon scalar.
Thus, the Schwarzschild black hole with  constant scalar ($\phi_c=\phi_H$) is determined as the horizon scalar of scalarized black hole when  performing nonlinear scalarization.
However, since we are working in the the EEHS theory with an inverted Higgs potential, it is clear that   no such a regularity condition exists.
Hence, the presence of $\phi_c$ does not imply multiple branches of scalarized EEH black holes and we expect to find single branch of the scalarized EEH black holes.

Furthermore, one needs to explore  the existence condition for scalarized  EEH black holes.
Firstly, let us  multiply $\phi$ to both sides of Eq. \eqref{non-ls} and integrate it by parts from the black hole horizon $r_+$ to infinity. Since the boundary term vanishes at the horizon and infinity,  we find the condition for the zero-integral
\begin{equation}
 \int_{r_+}^{\infty} d^4 x \sqrt{-g} \Big[  \nabla_\mu \phi \nabla^\mu \phi + \frac{\phi V'(\phi)}{4}   \Big] =0.
\end{equation}
The kinetic term of $ \nabla_\mu \phi \nabla^\mu \phi$ is given by  $N(r)\left( \partial_r \phi \right)^2  \geq 0$ because of $\phi=\phi(r)$. In this case,  the zero-integral condition implies $\phi V'(\phi) < 0$.
Assuming  $\phi(r)>0$ without any nodes,  $V'(\phi)<0$ implies
\begin{equation}
 -4 \beta \phi^3 + 2 \alpha \phi < 0 \to \phi(r)>\phi_c,
\end{equation}
where $\phi_c$ plays a role of  the lower bound on the presumed scalar hair $\phi(r)$, implying  EEH black hole with constant scalar hair. This means that the scalar hair of scalarized nondegenerate  EEH black hole should be  greater than the constant scalar for scalarized extremal EEH black hole.

At this stage,  one needs to impose  $V(\phi)<0$ which provides the other bound on the scalar as
\begin{equation}
\phi(r)> \phi_z=\sqrt{\frac{\alpha}{\beta}}>\phi_c.
\label{eq:phiz}
\end{equation}
The circumvention of scalar no-hair theorem can be
allowed because  $V(\phi)<0$ in the region of $\phi>\phi_z$  can violate the weak energy condition which corresponds to one of the imposed conditions for no-hair theorem.
As is shown in (right) Fig. 2, one finds that $V'(\phi)<0$ for $\phi>\phi_c=1$, while $V(\phi)<0$ for $\phi>\phi_z=1.414$ with $\alpha=2$ and $\beta=1$. 

Importantly, condition~(\ref{eq:phiz}) can also be derived from an integral constraint on the field equations. 
To this end, we define the weighted radial pressure
\begin{equation}
\mathcal F=e^{-\delta}
\left(\frac12N\phi'^2-\frac14V(\phi)\right).
\label{eq:Fdef}
\end{equation}
This quantity is proportional to the weighted radial component of the scalar stress-energy tensor, $e^{-\delta}T^r{}_r$. 
Combining Eqs.~(\ref{neom1})-(\ref{neom3}), we obtain the identity
\begin{equation}
\mathcal F'=-\frac{e^{-\delta}}{2r}\left[1-\frac{P^2}{r^2}+\frac{2\epsilon P^4}{r^6}+3N(r)\right]\phi'^2.
\label{eq:pressure}
\end{equation}
This identity fully accounts for the backreaction of the scalar field, with no explicit dependence on $V(\phi)$ on its right-hand side. 
When $1-\frac{P^2}{r^2}+\frac{2\epsilon P^4}{r^6}+3N(r)>0$, $\mathcal F$ is a nonincreasing function of the radial coordinate and decreases strictly wherever $\phi'\ne0$.

At a nondegenerate horizon, one has $N(r_h)=0$ and $N'(r_h)>0$, while asymptotic flatness and the decay of the scalar field require $\mathcal F(\infty)=0$. 
From Eq.~(\ref{eq:Fdef}), the horizon value is given by
\begin{equation}
\mathcal F(r_h)=-\frac14e^{-\delta_h}V(\phi_h).
\end{equation}
Suppose that $V(\phi_h)\ge0$, so that $\mathcal F(r_h)\le0$. 
The Einstein equation evaluated at the horizon then implies that $1-\frac{P^2}{r_h^2}+\frac{2\epsilon P^4}{r_h^6}>0$. 
For a magnetically charged EEH black hole, the radial derivative of the combination $1-\frac{P^2}{r^2}+\frac{2\epsilon P^4}{r^6}$ is given by $\frac{2P^2}{r^7}(r^4-6\epsilon P^2)$. 
If $\epsilon\le0$, or if $\epsilon>0$ and $r_h^4\ge6\epsilon P^2$, this combination increases monotonically throughout the exterior region and therefore remains positive. 
Since $N>0$ in the static exterior, Eq.~(\ref{eq:pressure}) implies that $\mathcal F$ cannot increase with radius.
A nonincreasing function with a nonpositive initial value cannot approach zero at infinity if it decreases strictly anywhere in the exterior.
Consequently, we must have $\phi'=0$ throughout the exterior, which, together with the boundary condition $\phi(\infty)=0$, implies $\phi=0$.

Under these geometric conditions, the existence of nontrivial scalar hair therefore requires $V(\phi_h)<0$.
The scalar field at the horizon must lie in the region where the inverted Higgs potential is negative, allowing the weighted radial pressure to take a positive value at the horizon and decrease toward zero at infinity.
The identity~(\ref{eq:pressure}) extends the radial pressure argument of Ref.~\cite{Fernandez-Gracia:2009ghl} to EEH theory and will also play a central role in our analysis of degenerate black holes with scalar hair in Sec.~\ref{sec:extremal}.

\subsection{Nonlinear scalarized C-horizon black holes}\label{sec:nonlinear}

We now construct asymptotically flat solutions with a nondegenerate horizon at $r=r_h$ using the spherically symmetric ansatz~(\ref{nansatz}). 
Introducing $\rho=r-r_h$, we expand the fields near the horizon as $N=N_1\rho+\cdots$, $\delta=\delta_h+\delta_1\rho+\cdots$, and $\phi=\phi_h+\phi_1\rho+\cdots$. 
The field equations evaluated at the horizon yield 
\begin{eqnarray}
N_1=\frac{1}{r_h}\left[1-\frac{P^2}{r_h^2}+\frac{2\epsilon P^4}{r_h^6}-\frac{r_h^2}{2}V(\phi_h)\right],\qquad
N_1\phi_1=\frac{V'(\phi_h)}{4},\qquad
\delta_1=-r_h\phi_1^2.\label{eq:hrel}
\end{eqnarray}
The corresponding Hawking temperature and entropy are given by $T_H=\frac{e^{-\delta_h}N_1}{4\pi}$ and $S=\pi r_h^2$, respectively.
Equation~(\ref{eq:hrel}) provides the initial data for numerical integration and explicitly shows how the scalar potential enters the horizon geometry. 
For a nondegenerate horizon, one requires  $N_1>0$. 
For the positive nodeless solutions considered here, the condition $\phi_h>\phi_z>\phi_c$ implies $V'(\phi_h)<0$ and hence $\phi_1<0$, indicating that the scalar field initially decreases away from the horizon, consistent with its vanishing asymptotic value.

In the asymptotic region, the falloff of the fields is governed by the positive scalar mass $\mu_s=\sqrt{2\alpha}$, with the asymptotic behavior given by
\begin{equation}
\phi(r)=a\,\frac{e^{-\mu_s r}}{r^{1+\mu_s M}}
\left[1+O(r^{-1})\right],\qquad
N(r)=B(r)+O(e^{-2\mu_s r}),\qquad \delta(\infty)=0.
\label{eq:yukawa}
\end{equation}
The exponential factor $e^{-\mu_s r}$ describes the Yukawa decay of the massive scalar field, while the additional factor $r^{-\mu_s M}$ arises from the long-range $2M/r$ correction to the metric.
The coefficient $a$ denotes the asymptotic scalar amplitude and will be used to characterize the scaling behavior at the cold end of the branch.
Because the scalar field decays exponentially, there is no independent scalar charge associated with the $1/r$ falloff of a massless scalar field, leaving the ADM mass $M$ and magnetic charge $P$ as the two asymptotic charges.

We integrate the field equations from both the horizon and infinity, matching $N$, $\phi$, and $\phi'$ at an intermediate radius, and subsequently construct the hairy branches by continuation in the coupling and $q$.
The boundary condition $\delta(\infty)=0$ fixes the normalization of the time coordinate, ensuring that $T_H$ corresponds to the Hawking temperature measured by a static observer at infinity.
Unless stated otherwise, we take $\epsilon/M^2=0.03$ and $\beta M^2=1$, with $M=1$ used to express all quantities in dimensionless form.

\begin{figure*}[t!]
   \centering
   \begin{minipage}[t]{0.32\textwidth}
       \centering
       \includegraphics[width=\linewidth]{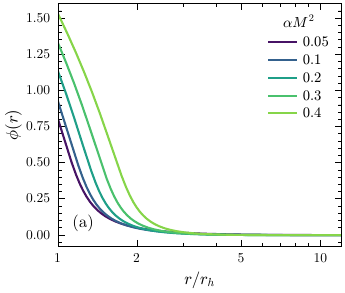}
   \end{minipage}
   \begin{minipage}[t]{0.32\textwidth}
       \centering
       \includegraphics[width=\linewidth]{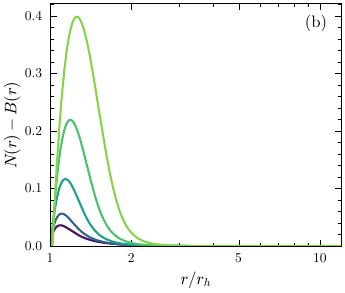}
   \end{minipage}
   \begin{minipage}[t]{0.32\textwidth}
       \centering
       \includegraphics[width=\linewidth]{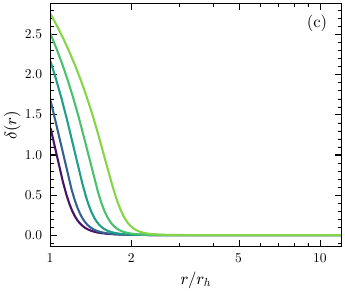}
   \end{minipage}
\caption{
Radial profiles of scalarized black holes at $M=1$, $q=1$, $\epsilon=0.03$, and $\beta=1$, for five potential couplings $\alpha M^2=0.05,\,0.1,\,0.2,\,0.3,\,0.4$. 
The panels show (a) the scalar field $\phi(r)$, (b) the metric difference $N(r)-B(r)$ relative to the bald EEH solution with the same $(M,P)$, and (c) the redshift function $\delta(r)$. 
The radial coordinate is normalized by the horizon radius $r_h$ of each hairy solution.
}
\label{fig:profiles}
\end{figure*}

Figure~\ref{fig:profiles} shows representative solutions for different values of $\alpha$ at fixed $q=1$ and $\beta=1$.
All scalar profiles are positive and nodeless, with $\phi(r)$ decreasing monotonically from its maximum value $\phi_h$ at the horizon and approaching the asymptotic behavior given by Eq.~(\ref{eq:yukawa}) at large radii.
The backreaction of the scalar field on the geometry is illustrated in Figs.~\ref{fig:profiles}(b) and \ref{fig:profiles}(c), where both the deviation of $N(r)$ from $B(r)$ and the redshift function $\delta(r)$ are most pronounced near the horizon and decrease rapidly in magnitude as the scalar field decays.
These features are consistent with the mass equation and the equation $\delta'=-r\phi'^2$, the latter of which can be integrated to give
\begin{equation}
\delta(r)=\int_r^\infty ds\,s\phi'(s)^2\ge0.\label{eq:deltaintegral}
\end{equation}
The presence of nontrivial scalar hair therefore necessarily leads to a positive horizon redshift $\delta_h$.

\begin{figure*}[t!]
   \centering
    \includegraphics[width=0.45\textwidth]{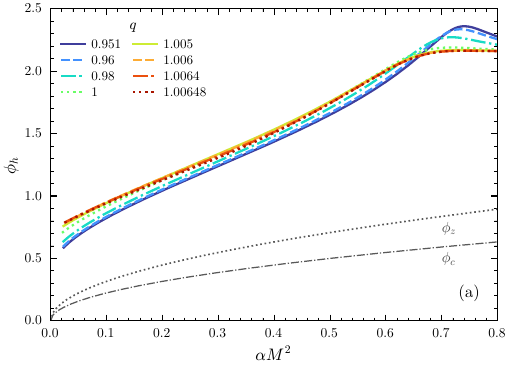}
    \includegraphics[width=0.45\textwidth]{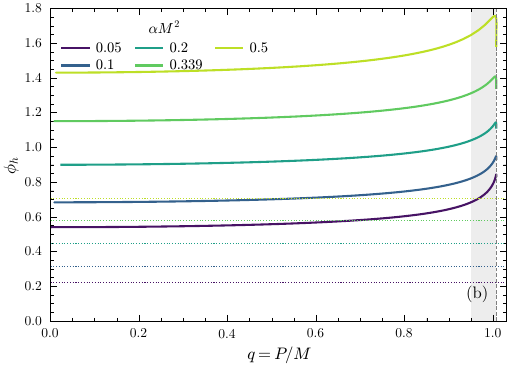}
\caption{
Horizon scalar $\phi_h$ of scalarized EEH black holes for $M=1$, $\epsilon=0.03$, and $\beta=1$. 
(a) $\phi_h$ as a function of $\alpha M^2$ for eight fixed values of $q$. 
The dotted and dash-dotted lines indicate the potential zero point at $\phi_z=\sqrt{\alpha/\beta}$ and its stationary point at $\phi_c=\sqrt{\alpha/(2\beta)}$, respectively, confirming the inequality $\phi_h>\phi_z>\phi_c$.
(b) $\phi_h$ as a function of $q$ for five fixed values of $\alpha M^2$. 
The dotted lines of matching colors indicate the corresponding values of $\phi_z$.
The gray band indicates the range $q_*\le q\le q_e$ in which the C-horizon exists, with the vertical line at its right boundary marking the bald extremal point $q=q_e$.
}
\label{fig:phih}
\end{figure*}

Figure~\ref{fig:phih} illustrates the dependence of the horizon scalar field on the model parameters.
At fixed $q$, $\phi_h$ increases with $\alpha$ in the small and intermediate coupling regimes, reaches a maximum near $\alpha M^2\simeq0.72$--$0.74$, and then decreases slightly.
The curves for different magnetic charges remain close to one another, indicating that the horizon value of the scalar field is primarily determined by the two parameters $(\alpha,\beta)$ of the scalar potential, while the magnetic charge affects its precise value mainly through the horizon radius and background curvature.
All nodeless solutions in both panels satisfy the inequality $\phi_h>\phi_z>\phi_c$, consistent with the requirement of a negative potential beyond $\phi_z$ and the lower bound on the scalar field at $\phi_c$ discussed in Sec.~\ref{sec:scalarP}.

At fixed $\alpha$, $\phi_h$ varies little over most of the charge range but increases rapidly as $q$ approaches $q_e$, as shown in Fig.~\ref{fig:phih}(b).
Although this increase coincides with a sharp decrease in temperature, it should not be interpreted as linearized scalar condensation on the extremal bald horizon, since Eq.~(\ref{eq:positive}) rules out the existence of such a bifurcation zero mode.
Instead, the hairy solutions constitute a nonlinear family distinct from the bald solutions.
In the limit $\alpha\to0$, the potential reduces to a purely negative quartic form, $V\to-4\beta\phi^4$~\cite{Guo:2025ksj}.
In this limit, where $\phi_z=\phi_c=0$, the hairy solutions still retain a finite scalar amplitude rather than necessarily reducing to the trivial configuration $\phi\equiv0$.
Thus, $\alpha$ controls the nonlinear structure of the hairy solutions rather than characterizing the onset of a tachyonic instability of EEHBHs.

\begin{figure*}[t!]
   \centering
    \includegraphics[width=0.45\textwidth]{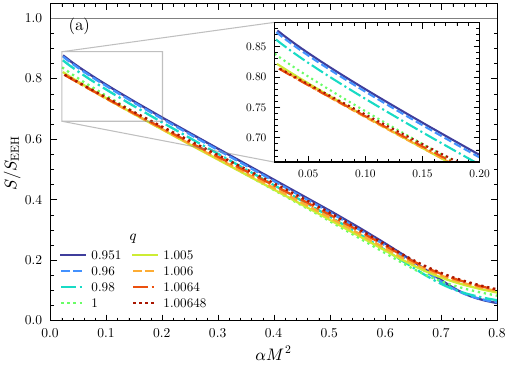}
    \includegraphics[width=0.45\textwidth]{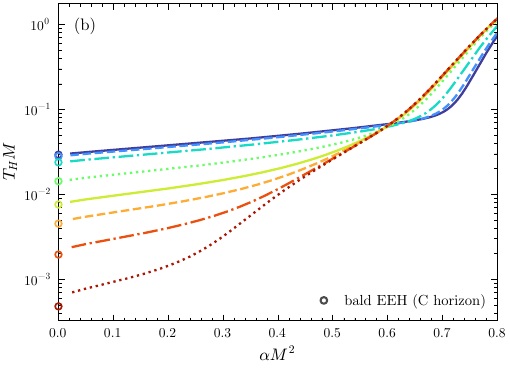}\\[2ex]
    \includegraphics[width=0.45\textwidth]{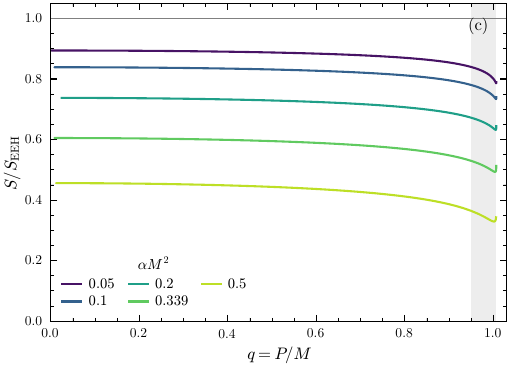}
    \includegraphics[width=0.45\textwidth]{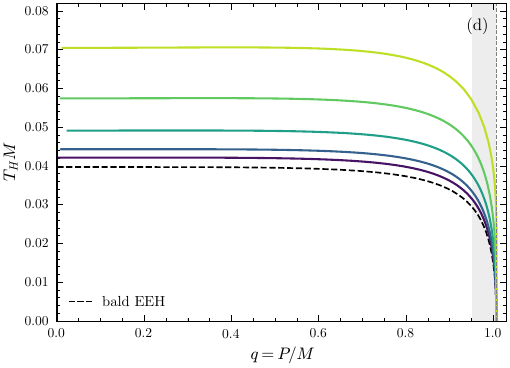}
\caption{
Entropy $S=\pi r_h^2$ (left) and Hawking temperature $T_H$ (right) of scalarized C-horizon black holes with $\epsilon=0.03$ and $M=1$, shown as functions of $\alpha M^2$ (top panels) and $q=P/M$ (bottom panels), with $\beta=1$. 
The open circles on each curve indicate the corresponding values for the bald EEHBHs with the same $(M,q)$ at the bifurcation points $\alpha=\alpha_0(q)$ where the hairy branches originate.}
\label{fig:thermoq}
\end{figure*}

We now turn to the thermodynamic properties of the hairy solutions.
Since hairy and bald EEH black holes with the same ADM mass and magnetic charge carry identical conserved charges, their horizon areas can be compared directly.
As shown in Figs.~\ref{fig:thermoq}(a) and \ref{fig:thermoq}(c), the entropy ratio satisfies
\begin{equation}
\frac{S}{S_{\rm EEH}}=\frac{r_h^2}{r_C^2(M,P)}<1,
\label{eq:entropycompare}
\end{equation}
where $r_C(M,P)$ is the C-horizon radius of the bald EEH solution.
At fixed $\alpha$, the entropy ratio varies slowly over most of the charge range and decreases further as extremality is approached.
This behavior reflects the contraction of the hairy horizon relative to that of the bald solution with the same conserved charges.
At fixed $(M,P)$, the larger horizon radius of the bald solution corresponds to a greater Bekenstein--Hawking entropy, indicating that the nodeless hairy solutions presented in Fig.~\ref{fig:thermoq} are entropically disfavored in this comparison.
However, entropy alone cannot establish dynamical instability and is therefore not a substitute for a perturbative mode analysis.

The Hawking temperature, by contrast, exhibits a different behavior.
Figures~\ref{fig:thermoq}(b) and \ref{fig:thermoq}(d) show that the hairy solutions have higher temperatures than their bald counterparts, $T_H>T_{\rm EEH}$, in the parameter region considered.
At fixed $\alpha$, $T_HM$ varies slowly over most of the charge range before decreasing rapidly within a narrow interval near $q=q_e$.
The two families of black holes nevertheless approach the zero-temperature limit differently.
While the temperature of the bald C-horizon vanishes at $q=q_e$, the hairy solutions can retain a nonzero temperature as they cross this point.
At larger values of $\alpha M^2$, the hairy horizon contracts significantly, accompanied by an increase in the Hawking temperature, as seen in the strong coupling regime of Fig.~\ref{fig:thermoq}(b).

\section{Approach to the zero-temperature limit}
\label{sec:approach}

The preceding numerical results show that the Hawking temperature of the hairy black holes decreases rapidly as $q$ approaches the extremal value $q_e$ of the bald EEH black hole, while the horizon value of the scalar field remains finite, with no indication that the hairy branch merges with the bald one.
The question then arises as to what geometry the hairy solutions approach in the zero-temperature limit.
To answer this question, we first identify the relevant scaling exponent on the bald extremal background and then examine the fully backreacted solutions to determine the limiting geometry and the associated low-temperature scaling laws.

\subsection{Extremal throat and low-temperature behavior}

At $q=q_e$, the bald EEH black hole satisfies $B(r_e)=B'(r_e)=0$, with $r_e$ the extremal horizon radius. 
Since $N_2\equiv B''(r_e)/2>0$, introducing $y=r-r_e$ gives the near-horizon metric
\begin{equation}
ds^2_{\rm NH}\simeq -N_2y^2dt^2+\frac{dy^2}{N_2y^2}+r_e^2d\Omega_2^2,\qquad
L_2^2=\frac{1}{N_2}.\label{eq:BR}
\end{equation}
This corresponds to a Bertotti--Robinson geometry of the form AdS$_2\times S^2$~\cite{Bertotti:1959pf,Robinson:1959ev}, with $L_2$ denoting the AdS$_2$ curvature radius.
In this extremal throat, the linearized scalar equation~\eqref{lin-eq} reduces to
\begin{equation}
\frac{d}{dy}\left(y^2\frac{d\phi}{dy}\right)=\Lambda\phi,\qquad
\Lambda=\frac{2\alpha+\ell(\ell+1)/r_e^2}{N_2}\equiv \frac{m^2_\ell}{N_2},
\label{eq:legendre}
\end{equation}
where $m_\ell^2$ denotes the effective mass of  linearized scalar on AdS$_2$ spacetime.
Substituting the power-law ansatz $\phi(y)\propto y^\lambda$ yields the indicial equation $\lambda(\lambda+1)=\Lambda$, whose two roots are given by
\begin{equation}
\lambda_\pm=-\frac12\pm\nu,\qquad
\nu=\sqrt{\frac14+\frac{m_\ell^2}{N_2}}.
\label{eq:nu}
\end{equation}
For $\alpha>0$, the effective mass squared $m_\ell^2$ is positive for all $\ell$, so the Breitenlohner-Freedman (BF) bound $m_\ell^2L_2^2\ge-1/4$ is always satisfied~\cite{Breitenlohner:1982jf}.
Consequently, the bald extremal throat exhibits no scalar instability associated with a violation of the BF bound.

To extend this analysis to near-extremal black holes, we recall that $r_C$ and $r_N$ denote the two horizons of the bald solution that may merge at extremality.
Near the extremal point, the metric function can be approximated as $B(r)\simeq N_2(r-r_C)(r-r_N)=N_2[(y-y_0)^2-\sigma^2]$, where $\sigma=(r_C-r_N)/2$ denotes half the separation between the two horizons and $y_0=r_0-r_e$ measures the displacement of their midpoint $r_0=(r_C+r_N)/2$ from the extremal horizon radius $r_e$.
Substituting this expression into Eq.~\eqref{lin-eq} and taking $r\simeq r_e$, we obtain the Legendre-type equation
\begin{equation}
\frac{d}{dy}\left\{\left[(y-y_0)^2-\sigma^2\right]\frac{d\phi}{dy}\right\}=\Lambda\phi.
\end{equation}
The general solution is given by
\begin{equation}
\phi(y)=
C_P P_{\lambda_+}\left(\frac{y-y_0}{\sigma}\right)+C_Q Q_{\lambda_+}\left(\frac{y-y_0}{\sigma}\right),
\end{equation}
where $P_{\lambda_+}$ and $Q_{\lambda_+}$ are Legendre functions of the first and second kinds, respectively, with $\lambda_+$ given by Eq.~(\ref{eq:nu}).
Since the second-kind solution diverges logarithmically at the outer horizon $y=y_0+\sigma$, requiring the scalar field to remain finite there imposes $C_Q=0$, leaving
\begin{equation}
\phi(y)=C_P P_{\lambda_+}\left(\frac{y-y_0}{\sigma}\right).
\end{equation}
Because $\lambda_+>0$, the amplitude of this solution grows rather than decays along the throat away from the horizon.
The solution regular at the horizon therefore does not yield a static bound state that also decays at infinity, consistent with the global positive-definite integral derived in Sec.~\ref{sec:linear}.

This behavior contrasts with spontaneous scalarization in certain nonminimally coupled theories~\cite{Guo:2026fga,Guo:2026wia}, where the near-horizon effective mass squared can become sufficiently negative to violate the AdS$_2$ BF bound.
In such cases, $\nu$ becomes imaginary, and the radial solutions exhibit oscillatory behavior in the logarithm of the radial coordinate.
Imposing the horizon and asymptotic boundary conditions on these solutions gives rise to discrete static zero modes and Miransky-type exponential scaling near extremality.
This scalarization mechanism is absent in the present theory because the effective mass squared is always positive ($m_\ell^2>0$). 

Nevertheless, the real exponent $\nu$ plays an important role in the low-temperature behavior of the hairy solutions.
The asymptotic behavior of a linearized scalar field in AdS$_2$ spacetime defines the scaling dimension
\begin{equation}
\Delta_+=\frac12+\nu=1+\lambda_+,
\label{eq:Delta}
\end{equation}
which is determined by the near-horizon curvature and the effective scalar mass of the bald extremal solution.
As we will show, although the bald background does not develop scalar hair through a tachyonic instability, $\Delta_+$ determines how the asymptotic scalar amplitude of the nonlinear hairy branch vanishes in the zero-temperature limit.
Thus, the linear perturbation spectrum of the bald extremal background governs the limiting behavior of a family of fully nonlinear scalarized black hole solutions.

\begin{figure*}[t!]
   \centering
    \includegraphics[width=0.3\textwidth]{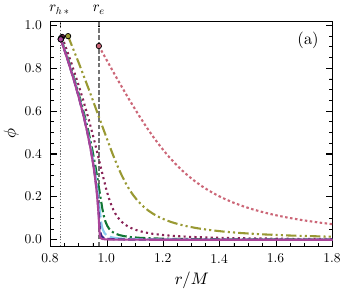}
    \includegraphics[width=0.3\textwidth]{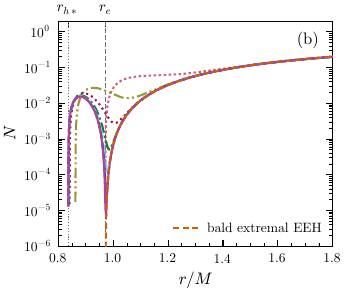}
    \includegraphics[width=0.3\textwidth]{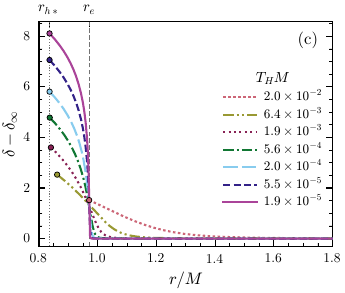}
\caption{
Radial profiles along a hairy branch at seven decreasing temperatures for $\alpha M^2=0.1$, $M=1$, and $\beta=1$.
The panels show (a) the scalar field $\phi$, (b) the metric function $N$, with the orange dashed curve representing the corresponding bald extremal EEH geometry, and (c) the redshift function relative to its asymptotic value, $\delta-\delta_\infty$. 
The vertical dotted lines indicate the bald extremal horizon radius $r=r_e$.}
\label{fig:coldprofiles}
\end{figure*}

We now turn to the nonlinear solutions that incorporate the full backreaction of the scalar field.
Figure~\ref{fig:coldprofiles} shows the radial profiles of the scalar field and metric functions at seven temperatures for fixed $\alpha M^2=0.1$.
As $T_H$ decreases, the scalar field remains finite near the hairy horizon but becomes progressively smaller outside $r_e$, as shown in Fig.~\ref{fig:coldprofiles}(a), indicating that the scalar hair becomes increasingly concentrated in the region $r<r_e$.
Meanwhile, the metric function $N(r)$ develops an increasingly deep local minimum, denoted by $N_{\rm dip}$, near $r=r_e$, beyond which the geometry approaches that of the bald extremal EEH black hole, as shown in Fig.~\ref{fig:coldprofiles}(b).
The redshift function $\delta(r)$ in Fig.~\ref{fig:coldprofiles}(c) exhibits an increasingly pronounced difference between the inner and outer regions as the temperature decreases.
Taken together, these features indicate the formation of a long throat near $r_e$, separating an inner region supporting scalar hair from an exterior that approaches the bald extremal geometry.

The expression for the Hawking temperature, $T_H=e^{-\delta_h}N_1/4\pi$, allows for two distinct routes to the zero-temperature limit.
The first corresponds to the conventional extremal limit, $N_1\to0$, in which the simple zero of the metric function becomes a double zero, giving rise to a degenerate horizon.
The second corresponds to $e^{-\delta_h}\to0$ while $N_1$ remains finite, so that the Hawking temperature measured at infinity vanishes even though the zero of $N(r)$ at the hairy horizon remains simple.
This alternative route to zero temperature is possible for scalarized black holes because of the redshift generated by the scalar field.
Since the temperature can vanish while the horizon remains an infinite-redshift surface, the suppression of Hawking radiation in this limit suggests a possible stable end state of black hole evaporation.

Our numerical results indicate that the hairy solutions follow the second route.
As the temperature decreases, the hairy horizon radius approaches a finite value $r_{h*}<r_e$, while the horizon scalar field and the radial derivative of $N$ at the horizon approach nonzero limiting values $\phi_{h*}$ and $N_{1*}$, respectively.
The vanishing temperature is therefore associated with $e^{-\delta_h}\to0$ as $\delta_h\to\infty$.
Integrating Eq.~(\ref{neom2}) gives $\delta_h=\int_{r_h}^\infty r\phi'^2dr$, which relates the accumulated redshift to the radial gradient of the scalar field.
As the throat near $r_e$ develops, this integral can diverge even though $N_1$ remains finite.

The low-temperature geometry thus consists of two distinct regions.
In the region $r<r_e$, the scalar hair persists and the hairy horizon retains a simple zero of $N(r)$, whereas outside $r_e$, the scalar field vanishes and the geometry approaches that of the bald extremal EEH black hole.
The throat separating these two regions becomes arbitrarily long as the temperature tends to zero.
The coexistence of an extremal exterior ($r>r_e$) and an inner horizon with a nonvanishing radial derivative of $N$ ($r<r_e$) therefore suggests a nonuniform zero-temperature limit.

\subsection{Nonlinear scaling solution and critical behavior}

To understand the formation of the long throat and its temperature dependence, we expand the fully backreacted field equations near $r=r_e$.
Using the small-field approximation $V\simeq4\alpha\phi^2$ and retaining the leading backreaction terms for $|y|\ll r_e$, we obtain
\begin{equation}
N'=2N_2y-r_eN\phi'^2-2\alpha r_e\phi^2,\qquad
\delta'=-r_e\phi'^2,\qquad
\big(e^{-\delta}N\phi'\big)'=2\alpha e^{-\delta}\phi.\label{eq:throat}
\end{equation}
The omitted term $-N/r$ is subleading for the scaling solution $N\sim y^2$ derived below.
On the inner side of the throat ($y<0$), we assume power-law behaviors $\phi\sim(-y)^p$ and $N\sim(-y)^s$.
Balancing the background curvature, scalar kinetic, and potential terms at leading order gives $p=1/2$ and $s=2$, while the redshift equation yields $\delta(y)\sim k\ln(-y/L)$, where $L$ is an arbitrary reference length.
We therefore write the scaling ansatz as
\begin{equation}
\phi(y)=\phi_0(-y)^{1/2},\qquad N(y)=n_0y^2,\qquad \delta(y)=k\ln\left(-y\right)+\delta_0, \qquad \text{for}\ y<0,
\label{eq:scalingansatz}
\end{equation}
with the coefficients determined by
\begin{equation}
\phi_{0\pm}^2=\frac{4k_\pm}{r_e},\qquad n_{0\pm}=N_2(2\nu\pm1)^2,\qquad k_\pm=\frac{2\nu\pm2}{2\nu\pm1}.
\label{eq:scaling}
\end{equation}
Here, $\nu$ is evaluated at $\ell=0$ in Eq.~(\ref{eq:nu}).
Equation~(\ref{eq:scalingansatz}) shows that $\phi\to0$ as $y\to0^-$, while its radial derivative diverges as $|\phi'|\propto(-y)^{-1/2}$.
Nevertheless, the kinetic combination entering the field equations behaves as $N\phi'^2=\frac{n_0\phi_0^2}{4}(-y)\to0$ and thus remains regular despite the divergent scalar gradient.
The scalar field can therefore vanish at the endpoint of the throat while still contributing to the geometry through its backreaction at leading order.

Although Eq.~(\ref{eq:scaling}) admits two formal branches, not both necessarily describe the hairy black hole solutions found numerically.
A real, nonzero scalar amplitude requires $k>0$, a condition that the $k_-$ branch fails to satisfy for $1/2<\nu\le1$.
When $\nu>1$, both branches are formally allowed, and we must further examine whether they can be matched to an interior solution with the prescribed horizon behavior.
To this end, we introduce small radial deformations of the scaling solution~(\ref{eq:scalingansatz}) as
\begin{equation}
\begin{aligned}
\phi&=\phi_0(-y)^{1/2}\left[1+c_1(-y)^\gamma\right],\\
N&=n_0y^2
\left[1+c_2(-y)^\gamma\right],\\
\delta&=k\ln\left(-y\right)+\delta_0+c_3(-y)^\gamma,
\end{aligned}
\end{equation}
where $c_i$ are small constants and $\gamma$ is the deformation exponent to be determined.
Substituting these expressions into Eq.~(\ref{eq:throat}) and retaining terms linear in $c_i$, we obtain the nontrivial deformation exponents for the $k_+$ branch,
\begin{equation}
\gamma\in\left\{\frac{2}{2\nu+1},-\frac{2\nu}{2\nu+1},-\frac{2\nu+2}{2\nu+1}
\right\}.
\label{eq:throateigen}
\end{equation}
For $\nu>1/2$, only the first exponent is positive, corresponding to a deformation that decays as $y\to0^-$, whereas the other two describe growing deformations that must be eliminated by the matching conditions.
The $k_+$ branch thus admits one nontrivial decaying mode.
In contrast, for $\nu>1$, the $k_-$ branch satisfies $0<k_-<1$ and has three negative nonzero deformation exponents, lacking the decaying mode required for asymptotic matching.
The local analysis therefore singles out the $k_+$ branch as a candidate for describing the inner hairy geometry, since it satisfies the leading-order field equations and possesses the asymptotic degree of freedom needed to match the interior solution.

Equation~(\ref{eq:scalingansatz}) also gives $g_{tt}=-Ne^{-2\delta}\propto(-y)^{2-2k_+}$ and $g_{rr}\propto y^{-2}$.
Since $k_+>1$, the radial dependence of the temporal metric component differs from the behavior $g_{tt}\propto y^2$ of the bald extremal throat.
Nevertheless, the Ricci scalar of the two-dimensional metric is given by $\mathcal R_{(2)}=-2n_{0+}(k_+-1)^2=-2N_2$, showing that the inner scaling geometry is also locally AdS$_2$ at leading order, with curvature radius $L_2=1/\sqrt{N_2}$.
It differs from the bald outer throat in the asymptotic region it covers, the radial profile of the scalar field, and the normalization of the time coordinate relative to infinity.

The scaling solution describes the inner region near $r=r_e$ in the zero-temperature limit, whereas at low but finite temperatures, this region has a finite extent and joins the exterior near $r_e$.
To characterize the transition between the two regions, we introduce a characteristic radial scale $\rho_c\ll r_e$ that tends to zero as $T_H\to0$.
If the transition is governed by a single scale, the quadratic behavior $N\sim y^2$ implies $N_{\rm dip}\propto\rho_c^2$ and $|r_{\rm dip}-r_e|\propto\rho_c$.
Integrating $r\phi'^2\simeq k_+/(-y)$ along the throat gives the temperature scaling
\begin{equation}
T_H\propto\rho_c^{k_+},
\label{eq:temperaturescale}
\end{equation}
which directly relates the Hawking temperature to the inner-throat exponent.
As $\rho_c$ decreases, the accumulated redshift increases and drives $T_H$ toward zero, even though the inner horizon remains nondegenerate.

We next consider the asymptotic scalar amplitude $a$ defined in Eq.~(\ref{eq:yukawa}).
In the outer linear throat, where $\rho_c\ll y\ll r_e$, the solution satisfying the asymptotic decay condition contains a leading contribution of the form $\phi_{\rm out}\sim a y^{\lambda_-}$.
For a nontrivial solution decaying at infinity, the coefficient of the $y^{\lambda_-}$ term must be nonzero, since otherwise the solution would correspond to a static zero mode excluded by Eq.~(\ref{eq:positive}).
On the inner side, the scalar field behaves as $\phi_{\rm in}\sim\rho_c^{1/2}$ at $|y|\sim\rho_c$.
Matching the scalar amplitudes in the transition region then yields 
\begin{equation}
a\propto\rho_c^{\frac12-\lambda_-}=\rho_c^{1+\nu}.
\label{eq:amatch}
\end{equation}
Eliminating $\rho_c$ in favor of $T_H$, we obtain three low-temperature power laws,
\begin{equation}
a\propto T_H^{\nu+\frac12}=T_H^{\Delta_+},\quad N_{\rm dip}\propto T_H^{\frac{2\nu+1}{\nu+1}},\quad |r_{\rm dip}-r_e|\propto T_H^{\frac{2\nu+1}{2(\nu+1)}},
\label{eq:laws}
\end{equation}
which can be tested numerically.
Although these relations describe different physical quantities, all three scaling exponents are determined by the single parameter $\nu$ obtained from the bald extremal background.
In particular, the temperature exponent of the asymptotic scalar amplitude $a$ coincides exactly with the AdS$_2$ scaling dimension $\Delta_+$.
This result shows that the perturbation spectrum of the bald extremal throat governs how an existing nonlinear hairy branch approaches zero temperature, even in the absence of a violation of the BF bound.
The scalar hair is not generated by a linear instability of the bald extremal solution.
Rather, the linear throat analysis determines the scaling exponents, while the full scalar backreaction governs the inner scaling geometry and its matching to the exterior.

\begin{figure*}[t!]
   \centering
   \includegraphics[width=0.3\textwidth]{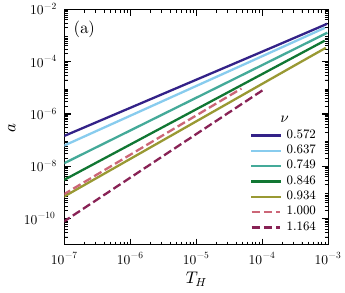}
   \includegraphics[width=0.3\textwidth]{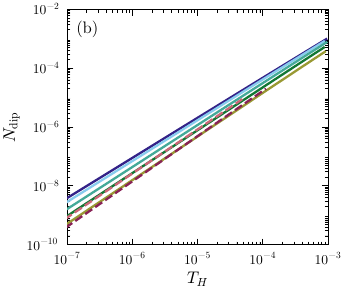}
   \includegraphics[width=0.3\textwidth]{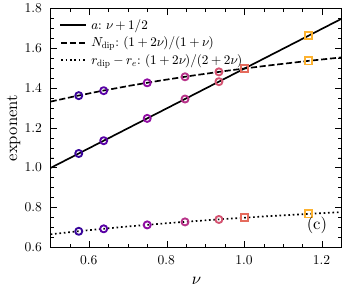}
\caption{
Low-temperature scaling along hairy branches at fixed magnetic charge.
Different colors indicate different values of $\nu$.
The solid curves primarily correspond to $P=0.8$, while the dashed curves correspond to magnetic charges close to the bald extremal value of $q$.
The panels show (a) the asymptotic scalar amplitude $a$ as a function of $T_H$, (b) the local minimum of the metric function $N_{\rm dip}$ as a function of $T_H$, and (c) the fitted power-law exponents compared with the analytic predictions of Eq.~(\ref{eq:laws}).
Circles and squares denote two sets of fixed-charge numerical data.
The solid, dashed, and dotted theoretical curves represent the scaling exponents of the asymptotic scalar amplitude, dip depth, and dip position, respectively.}
\label{fig:scaling}
\end{figure*}

To test these predictions numerically, we construct low-temperature hairy solutions along several branches with fixed $P=0.8$ and $\alpha=0.05$-$0.4$, together with two additional fixed-charge families close to the bald extremal charge-to-mass ratio.
As shown in Fig.~\ref{fig:scaling}(a), the asymptotic scalar amplitude follows approximately linear curves on logarithmic axes, with slopes that depend on $\nu$.
The dip depth $N_{\rm dip}$ also exhibits power-law behavior, as shown in Fig.~\ref{fig:scaling}(b), but with a different scaling exponent.
Both quantities are therefore governed by the same characteristic throat scale, although they exhibit different scaling powers.
We fit the logarithmic slopes over the approximate temperature range $10^{-8}\lesssim T_H<10^{-4}$ and compare the resulting exponents with the analytic predictions of Eq.~(\ref{eq:laws}) in Fig.~\ref{fig:scaling}(c).
The numerical exponents for the asymptotic scalar amplitude, dip depth, and dip position agree with their corresponding analytic curves.
Furthermore, this agreement confirms that the observed low-temperature behavior is governed by the $k_+$ branch, even when $\nu>1$ and both formal scaling branches are allowed.

\begin{figure*}[t!]
   \centering
   \includegraphics[width=0.42\textwidth]{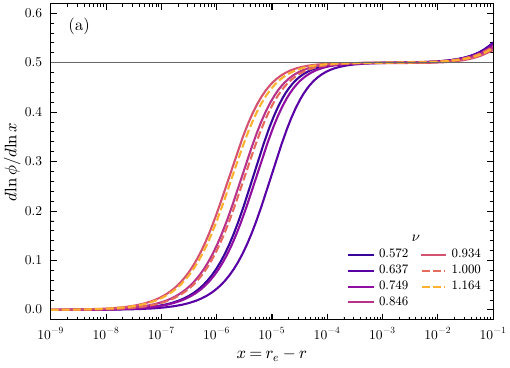}
   \includegraphics[width=0.42\textwidth]{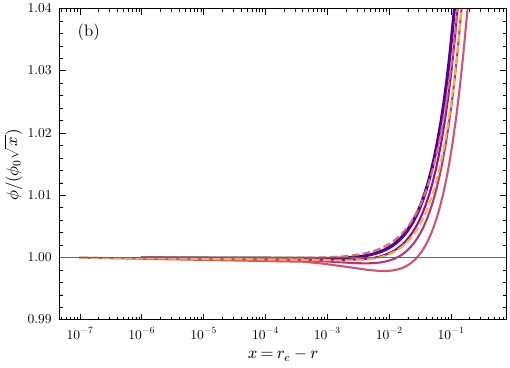}
\caption{
Direct numerical tests of the inner scaling throat with $y=r-r_e<0$.
(a) Local logarithmic slope $d\ln\phi/d\ln(-y)$ of the lowest-temperature solutions along different parameter branches.
The horizontal line indicates the predicted value of $1/2$.
(b) Ratio $\phi/(\phi_0\sqrt{-y})$ for directly constructed zero-temperature core solutions, which approaches unity at the throat endpoint, confirming the matching to the scaling solution of Eq.~(\ref{eq:scaling}).
The colors and line styles are the same as in Fig.~\ref{fig:scaling}.}
\label{fig:core}
\end{figure*}

The inner scalar profile provides an independent test of the scaling solution without relying on the temperature dependence of asymptotic quantities.
In the scaling region where $\phi\propto(-y)^{1/2}$, the local logarithmic slope $d\ln|\phi|/d\ln(-y)$ should approach $1/2$.
Figure~\ref{fig:core}(a) shows that the lowest-temperature numerical solutions approach this value over the developing scaling region for different values of $\alpha$ and magnetic charge.
Furthermore, as shown in Fig.~\ref{fig:core}(b), the ratio of the numerical scalar profile to the analytic prediction satisfies $\phi/(\phi_0\sqrt{-y})\to1$ as $y\to0^-$, confirming that the inner solution matches the scaling throat as it approaches $r_e$.
Together with the results presented in Fig.~\ref{fig:scaling}, these profiles provide consistent evidence for the same scaling mechanism through both the inner geometry and asymptotic observables.

Finally, we examine the geometry of the limiting configuration.
At any fixed radius $r>r_e$, the hairy solutions approach the bald extremal EEH geometry as the scalar field vanishes, whereas inside $r_e$, the scalar hair persists and a nondegenerate horizon of finite area remains at $r=r_{h*}$.
The throat connecting these two regions becomes increasingly long as the temperature decreases.
Using $N\simeq n_{0+}y^2$, we obtain the radial proper distance element
\begin{equation}
d\ell=\frac{dr}{\sqrt{N}}\simeq\frac{|dy|}{\sqrt{n_{0+}}\,|y|},
\end{equation}
which shows that the proper distance along the inner scaling region diverges logarithmically as $y\to0^-$.
The hairy interior and the bald extremal exterior thus become separated by an infinitely long throat in the zero-temperature limit.

\section{Constant and nonconstant scalar hair on extremal EEH black holes}\label{sec:extremal}

In the previous section, we showed that the zero-temperature limit of asymptotically flat hairy black holes consists of a bald extremal exterior and a hairy inner region containing a nondegenerate horizon, separated by an infinitely long throat.
This raises the question of whether the same theory admits asymptotically flat extremal black holes with a degenerate horizon and nontrivial scalar hair.
To address this question, we examine the conditions imposed by a degenerate horizon and investigate whether the resulting local scalar configurations can be extended to globally defined, asymptotically flat solutions.

\subsection{Constant scalar hair solution}\label{sec:constant}

For a static, spherically symmetric black hole with a degenerate horizon at $r_+$, the metric function satisfies $N(r_+)=N'(r_+)=0$.
Introducing $\rho=r-r_+$, we expand the metric function near the horizon as
\begin{equation}
N(r)=N_2\rho^2+N_3\rho^3+\cdots,
\qquad N_2>0.
\label{eq:extseries}
\end{equation}
The condition $N_2>0$ ensures the existence of a static region with $N>0$ outside the degenerate horizon and gives rise to an AdS$_2$ near-horizon geometry.
We further assume that the scalar and redshift functions remain finite at the horizon, with their horizon values denoted by $\phi_h=\phi(r_+)$ and $\delta_h=\delta(r_+)$, respectively. 

Under these assumptions, $N$ has at least a double zero at the degenerate horizon, and the kinetic combination $N\phi'^2$ tends to zero.
The leading-order terms of the Einstein equation~(\ref{neom1}) and the scalar equation~(\ref{neom3}) then yield
\begin{equation}
1-\frac{P^2}{r_+^2}+\frac{2\epsilon P^4}{r_+^6}=\frac{r_+^2}{2}V(\phi_h),\qquad V'(\phi_h)=0.
\label{eq:degr}
\end{equation}
These conditions relate the horizon radius, magnetic charge, and horizon value of the scalar field.
In particular, the scalar field must take a stationary value of its potential at the horizon, since a nonvanishing potential gradient cannot be balanced by the degenerate radial flux there.
For the inverted Higgs potential, the allowed horizon values are $\phi_h=0$ and $\phi_h=\pm\phi_c$, where $\phi_c=\sqrt{\alpha/(2\beta)}$, with the corresponding potential values $V(0)=0$ and $V(\pm\phi_c)=\alpha^2/\beta>0$.
This contrasts with the nonextremal hairy black holes constructed in the preceding sections, whose horizon scalar field lies in the negative-potential region.
Their horizon data therefore cannot approach those of a degenerate horizon while retaining the same scalar value.

The conditions in Eq.~(\ref{eq:degr}) apply only at the degenerate horizon and do not require the scalar field to remain constant throughout the exterior.
Expanding the Einstein equation to the next order and making use of the degenerate-horizon relation~(\ref{eq:degr}), we obtain
\begin{equation}
N_2=\frac{1}{r_+^2}\left(1-\frac{4\epsilon P^4}{r_+^6}\right)-V(\phi_h).
\label{eq:N2deg}
\end{equation}
Thus, the coefficient $N_2$, which determines the leading-order behavior of the metric function, also depends on the scalar potential at the horizon.
Only roots satisfying $N_2>0$ correspond to the cold extremal horizons with an AdS$_2$ throat considered here.

If the scalar field is constant throughout the exterior, the scalar equation restricts its value to one of the three stationary points of the potential.
The choice $\phi\equiv0$ recovers the bald EEH solution, whereas for $\phi\equiv\pm\phi_c$, the scalar kinetic term vanishes and the positive potential gives rise to an effective cosmological constant
\begin{equation}
\Lambda_{\rm eff}=\frac{V(\phi_c)}{2}=\frac{\alpha^2}{2\beta}>0.
\label{eq:lambdaconst}
\end{equation}
The corresponding metric function is
\begin{equation}
N(r)=1-\frac{2M}{r}+\frac{P^2}{r^2}-\frac{2\epsilon P^4}{5r^6}-\frac{\Lambda_{\rm eff}}{3}r^2.
\end{equation}
A nonzero constant scalar field therefore leads to an EEH--de Sitter black hole rather than an asymptotically flat extremal scalarized solution.

We now employ the entropy-function method~\cite{Sen:2005wa,Astefanesei:2007bf,Sen:2007qy} to independently verify the degenerate-horizon conditions.
The near-horizon symmetry allows us to determine the horizon radius, the AdS$_2$ curvature radius, and the horizon value of the scalar field directly from the action, as well as to compute the extremal entropy.
For an extremal solution with an AdS$_2\times S^2$ near-horizon geometry, we adopt the ansatz
\begin{equation}
ds^2=v_0\left(-\varrho^2dt^2+\frac{d\varrho^2}{\varrho^2}\right)+v_1d\Omega_2^2,\qquad
\phi=\phi_h,\qquad A=P\cos\theta\,d\varphi.
\label{eq:BRansatz}
\end{equation}
Here, $v_0$ and $v_1$ denote the squared radii of AdS$_2$ and $S^2$, respectively, with $v_0=1/N_2$ and $v_1=r_+^2$.
Substituting this ansatz into the action and integrating over the two-sphere yields the reduced Lagrangian
\begin{equation}
\mathcal L=\frac12\left[v_0-v_1-\frac{v_0v_1V(\phi_h)}{2}-\frac{v_0P^2}{v_1}+\frac{2v_0\epsilon P^4}{v_1^3}\right].
\label{eq:Lbr}
\end{equation}
Since the near-horizon ansatz for a purely magnetic black hole contains no independent electric field, no electric Legendre transform is required, and the entropy function reduces to $\mathcal E=-2\pi\mathcal L$.
Extremizing $\mathcal E$ with respect to $v_0$, $v_1$, and $\phi_h$ yields three algebraic equations,
\begin{align}\label{eq:entropyext}
& v_1=\frac{v_1^2V(\phi_h)}{2}+P^2-\frac{2\epsilon P^4}{v_1^2},\\
& \frac{1}{v_0}=-\frac{V(\phi_h)}{2}+\frac{P^2}{v_1^2}-\frac{6\epsilon P^4}{v_1^4},\\
& V'(\phi_h)=0.
\end{align}
The first two equations determine the squared radii $v_1$ and $v_0$ of the two-sphere and AdS$_2$ spacetime, respectively, while the third requires the horizon scalar field to lie at a stationary point of its potential.
Substituting $v_1=r_+^2$ and $v_0=1/N_2$ reproduces Eqs.~(\ref{eq:degr}) and (\ref{eq:N2deg}), demonstrating that the entropy-function method and the direct near-horizon expansion yield the same constraints.

The condition $\partial\mathcal L/\partial v_0=0$ further gives $\mathcal L_{\rm ext}=-v_1/2$ at the extremum.
The extremal entropy is therefore
\begin{equation}
\mathcal E_{\rm ext}=-2\pi\mathcal L_{\rm ext}=\pi v_1=\frac{A_h}{4}.
\label{eq:Eext}
\end{equation}
Here, $A_h=4\pi v_1$ denotes the horizon area, and the resulting entropy agrees with the Bekenstein-Hawking area law.

\begin{figure*}[t!]
   \centering
   \includegraphics[width=0.6\textwidth]{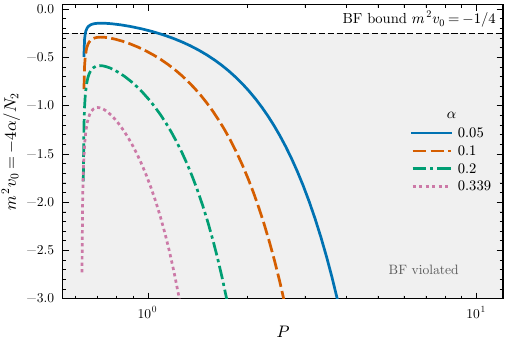}
\caption{
BF parameter $m^2v_0=-4\alpha/N_2$ for the AdS$_2$ throat of a cold extremal EEH--de Sitter black hole with a constant scalar field $\phi\equiv\phi_c$, for $\beta=1$ and $\epsilon=0.03$.
Different curves correspond to different values of $\alpha$.
The horizontal dashed line indicates the BF bound $-1/4$, below which scalar fluctuations violate the local AdS$_2$ stability condition.}
\label{fig:dS}
\end{figure*}

Finally, we examine scalar perturbations in the near-horizon region of the nonzero constant-scalar solution.
Although the full solution with $\phi\equiv\phi_c$ has de Sitter asymptotics, its cold extremal horizon admits an AdS$_2\times S^2$ throat, allowing us to assess the local stability of scalar fluctuations using the BF bound.
Introducing the perturbation $\phi=\phi_c+\delta\phi$ and noting that $V'(\phi_c)=0$, we obtain the effective mass squared from the linearized scalar equation,
\begin{equation}
m_c^2=\frac{V''(\phi_c)}{4}
=-4\alpha<0,
\qquad
m_c^2L_2^2=-\frac{4\alpha}{N_2}.
\label{eq:bfconstant}
\end{equation}
The negative mass squared reflects the fact that $\phi_c$ is a local maximum of the inverted Higgs potential, in contrast to the positive mass squared $m_0^2=2\alpha$ at $\phi=0$.
The spherically symmetric mode with $\ell=0$ has the lowest effective mass squared and therefore provides the most stringent test of the BF stability condition.
For this mode, the BF bound $m_c^2L_2^2=-4\alpha/N_2\ge-1/4$ is equivalent to $N_2\ge16\alpha$.

This condition depends on both the curvature of the scalar potential at its stationary point and the curvature scale of the near-horizon geometry.
A negative mass squared $m_c^2=-4\alpha$ does not by itself imply a violation of the BF bound, since its magnitude must be sufficiently large relative to the AdS$_2$ curvature scale.
Figure~\ref{fig:dS} shows the BF parameter for $\beta=1$ and $\epsilon=0.03$ at several values of $\alpha$.
For the cold extremal branches with $\alpha=0.1$, $0.2$, and $0.339$, the parameter $m_c^2L_2^2$ lies below $-1/4$, whereas for $\alpha=0.05$, it remains above the bound over part of the magnetic-charge range.

The stationary points at $\phi=0$ and $\phi=\pm\phi_c$ therefore exhibit distinct perturbative properties.
While the bald extremal EEH throat at $\phi=0$ always satisfies the BF bound owing to its positive scalar mass squared, the negative mass squared at $\phi=\pm\phi_c$ can lead to a violation of the BF bound in the cold extremal throat.
This analysis, however, concerns only the local stability of the near-horizon region.
Establishing the stability of the full EEH-de Sitter black hole requires solving the perturbation equations throughout the static region, subject to appropriate boundary conditions at both the black hole and cosmological horizons.

\subsection{Nonconstant scalar hair solution  in the extreme theory}

The horizon condition $V'(\phi_h)=0$ does not preclude a radial variation of the scalar field outside the horizon.
Since the radial scalar equation has a regular singular point at a degenerate horizon, it admits Frobenius deformations that can involve noninteger powers.
Setting $\phi=\phi_h+\delta\phi$, we obtain the linearized scalar equation near the degenerate horizon,
\begin{equation}
N_2\frac{d}{d\rho}\left(\rho^2\frac{d\,\delta\phi}{d\rho}\right)=m_h^2\,\delta\phi, \qquad 
m_h^2=\frac{V''(\phi_h)}{4}.\label{eq:indicial}
\end{equation}
Here, $m_h^2$ is determined by the curvature of the scalar potential at the stationary horizon value, while $N_2$ sets the curvature scale of the near-horizon AdS$_2$ geometry.
Substituting $\delta\phi=c\rho^\lambda$ yields the indicial equation $N_2\lambda(\lambda+1)=m_h^2$, whose two roots are given by
\begin{equation}
\lambda_\pm=-\frac12
\pm\sqrt{\frac14+\frac{m_h^2}{N_2}}.
\label{eq:frobroots}
\end{equation}
These roots determine whether local scalar deformations decay or grow as $\rho\to0^+$ and whether they are compatible with the assumed behavior at the degenerate horizon.

At the stationary point $\phi_h=0$, we have $m_h^2=2\alpha>0$, so that $\lambda_+>0$ and $\lambda_-<-1$.
The negative root must be discarded because it leads to a divergent scalar field at the horizon, whereas the positive root allows the scalar field to vanish at the horizon while developing a nonzero profile outside it.
Retaining this mode and its leading backreaction, we obtain~\cite{Astefanesei:2019pfq}
\begin{equation}
\phi(r)=c\rho^{\lambda_+}+\cdots,\quad
\delta(r)=\delta_h-\frac{r_+\lambda_+^2c^2}{2\lambda_+-1}\rho^{2\lambda_+-1}+\cdots,\quad
N=N_2\rho^2-N_2r_+\lambda_+c^2\rho^{2\lambda_++1}+\cdots\label{eq:frob}
\end{equation}
where $r_+$ denotes the degenerate horizon radius and $c$ characterizes the amplitude of the local scalar deformation.
The backreaction term in $N$ is subleading relative to $\rho^2$ only when $\lambda_+>1/2$, which is also the condition for the redshift function to remain finite at the horizon.
For $\lambda_+\le1/2$, the expansion about the fixed degenerate-horizon geometry is no longer self-consistent, and the leading-order geometry must be reconsidered by incorporating the scalar backreaction.

The situation is different at the other stationary points, $\phi_h=\pm\phi_c$.
Equation~\eqref{eq:bfconstant} shows that both indicial roots in Eq.~(\ref{eq:frobroots}) have negative real parts, being negative real roots when $1/4-4\alpha/N_2\ge0$ and forming a complex-conjugate pair with real part $-1/2$ otherwise.
In neither case can a nontrivial Frobenius deformation vanish at the horizon.
Although the constant-scalar solutions with $\phi=\pm\phi_c$ constructed in the previous subsection satisfy the algebraic horizon conditions, small radial deformations cannot produce nonconstant solutions with the required finite scalar behavior at the horizon.

The local analysis therefore leaves only deformations about $\phi_h=0$ with $\lambda_+>1/2$ as candidates that preserve both a finite horizon redshift and the leading double-zero structure of the metric function.
For a given magnetic charge configuration, the extremal horizon radius $r_e$, the coefficient $N_2$, and the exponent $\lambda_+$ are fixed by the bald background, while the scalar amplitude $c$ remains a locally free parameter.
Whether there exists a value of $c$ for which the scalar field decays at infinity is a global question that must be addressed using the full radial equations.

The weighted pressure identity derived in Sec.~\ref{sec:scalarP} provides a global constraint on these candidate solutions.
The asymptotic decay condition requires $\mathcal F(\infty)=0$, while for a degenerate horizon with finite redshift and $N\phi'^2\to0$, Eq.~(\ref{eq:Fdef}) gives
\begin{equation}
\mathcal F(r_+)=-\frac14e^{-\delta_h}V(\phi_h).
\label{eq:FhExt}
\end{equation}
Since the allowed stationary horizon values, $\phi_h=0$ and $\phi_h=\pm\phi_c$, correspond to zero or positive potential energies, the weighted pressure satisfies $\mathcal F(r_+)\le0$.

Furthermore, Eqs.~(\ref{eq:degr}) and (\ref{eq:N2deg}) imply that $1-\frac{P^2}{r_+^2}+\frac{2\epsilon P^4}{r_+^6}\ge0$ and $2r_+N_2+r_+V(\phi_h)>0$.
Under these horizon conditions, the radial derivative $2P^2(r^4-6\epsilon P^2)/r^7$ is positive throughout the region $r>r_+$, irrespective of the sign of $\epsilon$.
Together with $N>0$ in the static exterior, this ensures that $1-\frac{P^2}{r^2}+\frac{2\epsilon P^4}{r^6}+3N(r)>0$, and hence
\begin{equation}
\mathcal F'(r)\le0, \qquad r>r_+.
\label{eq:Fmonotone}
\end{equation}
This monotonicity imposes a global obstruction to the existence of nonconstant scalar hair.
Starting from a nonpositive value at the degenerate horizon, the weighted pressure cannot increase anywhere in the static exterior.
Any nontrivial radial variation of the scalar field would lead to a strict decrease in $\mathcal F$, preventing it from approaching zero at infinity.
The only solution compatible with both endpoint conditions is therefore
\begin{equation}
\phi(r)\equiv0,\qquad r\ge r_+.
\end{equation}
Thus, within the class of static, spherically symmetric, and asymptotically flat spacetimes considered here, a black hole with a degenerate outer horizon, finite horizon redshift, and the assumed bounded-field behavior cannot support nonconstant scalar hair.

The preceding argument assumes that the redshift function remains finite at the horizon.
Since the zero-temperature limit investigated in the previous section develops a divergent redshift, we must also examine whether an outer throat with infinite redshift can evade this obstruction.
To this end, we solve the reduced throat equations~(\ref{eq:throat}) directly on the outer side of the throat, $y=r-r_e>0$, using the scaling ansatz
\begin{equation}
\phi=\phi_0y^{1/2},\qquad N=n_0y^2,\qquad e^{-\delta}=C\,y^k.
\label{eq:outeransatz}
\end{equation}
Here, $C>0$ and $k>0$, ensuring that $e^{-\delta}\to0$ as $y\to0^+$.
The coefficients are determined as
\begin{equation}
\phi_0^2=\frac{4k}{r_e},\qquad
n_0=2N_2+8\alpha-2\sqrt{N_2(N_2+8\alpha)},\qquad k=\frac{\sqrt{N_2(N_2+8\alpha)}+N_2-8\alpha}{8\alpha}.
\label{eq:extthroat}
\end{equation}
For $\alpha>0$, the coefficient $n_0$ is positive, whereas the condition $k>0$ requires $\alpha<3N_2/8$.
This is precisely the parameter range in which the positive Frobenius exponent at $\phi_h=0$ satisfies $\lambda_+<1/2$.
Although the usual finite-redshift expansion is no longer self-consistent once scalar backreaction is included, the reduced equations still admit a local scaling solution with infinite redshift.
Substituting this solution into the definition of the weighted pressure yields
\begin{equation}
\mathcal F(y)=-\frac{Cn_0\phi_0^2(1+k)}{4}y^{k+1}+\cdots<0,
\label{eq:outerpressure}
\end{equation}
showing that $\mathcal F$ approaches zero as $y\to0^+$ but becomes negative immediately outside the throat endpoint.
Since $\mathcal F'\le0$ throughout the outer region, the weighted pressure cannot subsequently increase to the value required by the asymptotic condition $\mathcal F(\infty)=0$.
The infinite-redshift scaling solution is therefore locally admissible but cannot be extended to an asymptotically flat black hole with nonconstant scalar hair.

The same global weighted pressure identity thus constrains both degenerate horizons with finite redshift and outer infinite-redshift endpoints satisfying the bounded-field assumptions considered above.
In the former case, the weighted pressure is nonpositive at the horizon, whereas in the latter, it vanishes at the throat endpoint and becomes negative immediately outside it.
In neither case can a nontrivial scalar profile satisfy the asymptotic boundary condition.

\begin{figure*}[t!]
   \centering
   \includegraphics[width=0.42\textwidth]{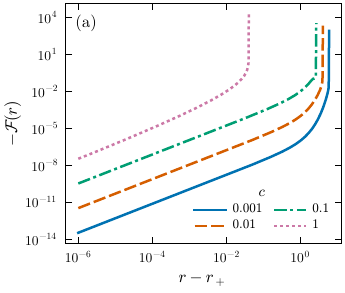}
   \includegraphics[width=0.42\textwidth]{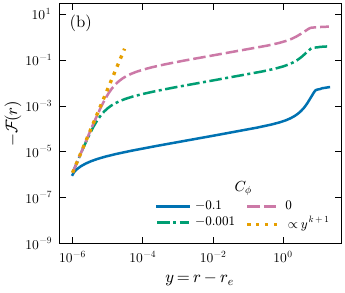}
\caption{
Numerical tests of candidate extremal solutions with nonconstant scalar hair for $\beta=1$ and $\epsilon=0.03$.
(a) Negative weighted pressure $-\mathcal F(r)$ for different Frobenius amplitudes $c$ near a degenerate horizon with $\phi_h=0$, $P=0.8$, $\alpha=0.6$, and $\lambda_+>1/2$.
(b) Negative weighted pressure for relative deformations of the outer infinite-redshift scaling solution with $\alpha=0.1$ and $\lambda_+<1/2$.
The orange dotted line indicates the predicted $y^{k+1}$ scaling, where $y=r-r_e$.}
\label{fig:search}
\end{figure*}

To verify these analytic results numerically, we integrate the full radial equations outward from several classes of local candidate solutions, with the results summarized in Fig.~\ref{fig:search}.
For a degenerate horizon with $\phi_h=0$, we consider Frobenius deformations satisfying $\lambda_+>1/2$.
Figure~\ref{fig:search}(a) shows the negative weighted pressure $-\mathcal F(r)$ for different scalar amplitudes $c$ at $P=0.8$ and $\alpha=0.6$.
This quantity increases with radius and grows rapidly as some solutions cease to exhibit regular behavior, directly illustrating the monotonicity expressed in Eq.~(\ref{eq:Fmonotone}).
Although varying the local scalar amplitude $c$ modifies the outward evolution of the solutions, it cannot restore the vanishing weighted pressure at infinity once the scalar field develops a nontrivial radial profile.
For the outer scaling candidates with $\lambda_+<1/2$, Fig.~\ref{fig:search}(b) confirms the power-law behavior predicted by Eq.~(\ref{eq:outerpressure}).
The numerical results agree with the analytic $y^{k+1}$ scaling near the throat endpoint, but the corresponding solutions likewise fail to satisfy the required asymptotic decay of the scalar field.

Finally, these results clarify the nature of the nondegenerate zero-temperature limit discussed in the previous section.
The nondegenerate scalarized black holes can exist because their horizon scalar field lies in the region where $V(\phi_h)<0$, providing the negative potential required to support a nontrivial scalar profile in the exterior.
This condition is closely related to the violation of the weak energy condition.
At a degenerate horizon, however, the field equations require $V'(\phi_h)=0$, and the potential is nonnegative at all stationary points of the inverted Higgs potential, $V(\phi_h)\ge0$.
The horizon conditions that support scalar hair on nondegenerate black holes therefore cannot be maintained at a degenerate horizon.
The global weighted pressure identity further rules out the existence of a nontrivial, asymptotically flat extremal exterior under the stated assumptions.

\section{Discussions }

We have studied the scalarization of magnetically charged EEH black holes by considering  a minimally coupled real scalar field, with particular attention to the thermodynamics and zero-temperature limit of the hairy solutions. 
For the inverted Higgs potential $V(\phi)=4(\alpha\phi^2-\beta\phi^4)$, scalar perturbations about the bald background have a positive mass squared $m_s^2=2\alpha$, and there are no static zero modes associated with the onset of spontaneous scalarization.
The scalar hair found here is instead supported by the negative region of the potential and its nonlinear gravitational backreaction. 
This mechanism is distinct from spontaneous scalarization driven by tachyonic instabilities in nonminimally coupled theories.

By solving the full field equations, we constructed asymptotically flat hairy black holes with nondegenerate horizons, whose scalar field has a finite amplitude near the horizon and exhibits Yukawa decay at large radii.
Compared with bald black holes of the same ADM mass and magnetic charge, the nodeless hairy solutions studied here have smaller horizon area and lower entropies, but higher Hawking temperatures throughout the parameter region where both families of solutions coexist.

In this work, a central finding is that nondegenerate hairy black holes can approach the zero-temperature limit without their horizons becoming degenerate.
As the temperature decreases, the exterior geometry approaches that of the bald extremal EEH black hole, while nontrivial scalar hair and a finite-area horizon persist in the inner region. 
An increasingly long throat separates the two regions and produces a growing gravitational redshift. 
The vanishing Hawking temperature therefore results from the divergent redshift rather than the development of a double zero of the metric function at the hairy horizon.
From the fully backreacted field equations, we derived the inner scaling solution characterized by $\phi\propto(r_e-r)^{1/2}$ and $N\propto(r_e-r)^2$, and obtained the low-temperature scaling laws~\eqref{eq:laws} by matching the inner and outer regions.
The predicted scaling exponents agree well with the numerical results over the parameter range investigated.
In particular, the temperature exponent $\Delta_+$ of the asymptotic scalar amplitude coincides with the AdS$_2$ scaling dimension of the bald extremal background.
Hence, the linear perturbation spectrum of the bald extremal throat governs the low-temperature behavior of a hairy branch, even though the BF bound is satisfied and no tachyonic instability occurs.
In contrast to the logarithmic oscillations and Miransky-type scaling associated with BF-bound violation in nonminimally coupled theories~\cite{Guo:2026wia,Guo:2026fga}, the approach to zero temperature in the present theory is characterized by continuous power laws with real exponents.

Our independent analysis of degenerate horizons further shows that asymptotically flat extremal EEH black holes cannot support nonconstant scalar hair under the assumptions considered here.
The degenerate-horizon conditions require $V'(\phi_h)=0$, restricting the horizon scalar  to a stationary point of the potential. 
Solutions with a nonzero constant scalar field acquire a positive effective cosmological constant and thus correspond to EEH-de Sitter black holes.
For nonconstant scalar profiles, the monotonicity of the weighted radial pressure excludes solutions that simultaneously satisfy the assumed degenerate-horizon conditions and asymptotic flatness. 
The same obstruction applies to candidate outer infinite-redshift throats satisfying the corresponding bounded-field conditions. 
Consequently, the zero-temperature limit of the nondegenerate hairy branch does not correspond to a conventional extremal hairy black hole with a degenerate horizon, but instead exhibits a nonuniform limiting geometry in which an infinitely long throat separates a hairy core from a bald extremal exterior.
These results demonstrate that the vanishing Hawking temperature does not necessarily imply that the original hairy horizon becomes degenerate.

The present analysis is restricted to static, spherically symmetric, and purely magnetic configurations.
The numerical results cover the range of couplings investigated in this work, while the extremal no-hair result relies on the stated horizon conditions and asymptotically flat boundary conditions.
An important direction for future work is to determine the dynamical stability of the hairy black holes through perturbation analysis.
It would also be useful to examine curvature invariants and tidal fields measured by freely falling observers in the zero-temperature limit to assess whether the inner and outer geometries admit further extensions.
Extending the analysis to electrically charged or rotating black holes, as well as to other nonlinear electrodynamics theories, would help establish the extent to which the infinite-redshift throat and its associated scaling laws are generic.

\vspace{1cm}

{\bf Acknowledgments}
 \vspace{1cm}
 
 Y.S.M. is supported by the National Research Foundation of Korea (NRF) grant funded by the Korea government(MSIT) (RS-2022-NR069013).
 
\end{document}